\documentclass[10pt,twocolumn]{article}
\usepackage[T1]{fontenc}
\usepackage[utf8]{inputenc}
\usepackage[a4paper,margin=20mm]{geometry}
\usepackage{graphicx}
\usepackage{capt-of}
\usepackage{float}
\usepackage{microtype}
\usepackage[hidelinks]{hyperref}
\renewenvironment{abstract}{\section*{\abstractname}}{\par}
\title{EIDORA: The Embedding Space Explorer for Collection Data}
\author{Tillmann Ohm\\
\small Department of Digital Humanities and Social Studies\\
\small Friedrich-Alexander-Universit\"at Erlangen-N\"urnberg\\
\small \href{mailto:mail@eidora.org}{mail@eidora.org}}
\date{}
\begin{document}
\onecolumn
\maketitle
\begin{center}
\includegraphics[width=\textwidth]{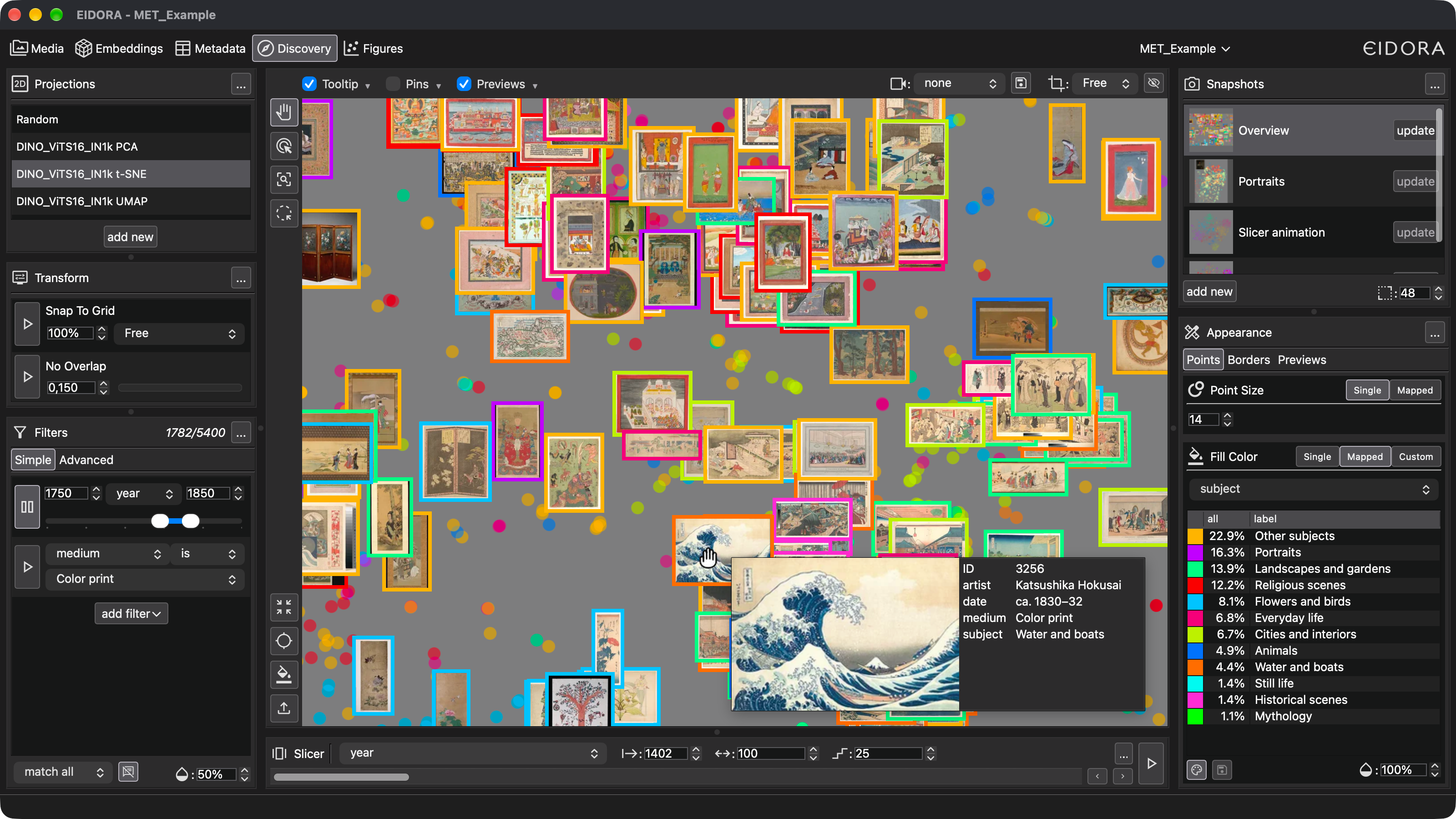}
\captionof{figure}{\textbf{Discovery} workspace in EIDORA 0.3 (macOS/dark mode). The interactive \emph{Canvas} (center) displays 2D projections as point clouds or progressively loading media previews, supporting spatial navigation, detailed item inspection, nearest-neighbor search, lasso-based grouping, customizable visual overlays, and camera view configuration. Surrounding panels: \emph{Projections} (top left) for managing projections generated from dimensionality reduction or imported; \emph{Transform} (middle left) for arranging items towards a grid or reducing overlap; \emph{Filters} (bottom left) for combining value- and range-based filters or constructing advanced nested queries; \emph{Slicer} (bottom center) for rolling-window filtering of ordered data, such as time series; \emph{Snapshots} (top right) for saving and restoring views used in figure and animation production; and \emph{Appearance} (bottom right) for metadata-driven visual encodings of categorical and continuous variables, including conditional markers.}
\label{fig:discovery}
\end{center}
\vspace{1em}

\begin{abstract}
EIDORA is a desktop application for the exploratory visual analysis of collection data and their vector representations. Interactive 2D projections, combined with navigation, filtering, and visual encodings, allow researchers to investigate patterns and relationships, examine changes across time or other ordered dimensions, and compare alternative representations of the same material. Embedding computation, clustering, and dimensionality reduction can be performed locally or imported as existing vector data and analytical results, allowing the workflow to be entered at different stages of a research project. A hosted Model Zoo provides a growing selection of text, image, video, audio, and multimodal embedding models for download and local execution, while flexible import options support a wide range of vector data formats. EIDORA records model information, computational methods, and parameters to support documentation and reproducibility, while integrated tools produce publication-ready figures and animations from saved analytical views.
\end{abstract}

\twocolumn

\section{Exploring Embedding Spaces}

Researchers increasingly analyze collections of text, images, video, audio, and other media through numerical vector representations such as embeddings. These multidimensional spaces allow relationships among items to be explored through distances, neighborhoods, and global structures, including across languages and modalities when shared representations are available. Like networks, embedding spaces can become epistemic spaces in their own right. In the context of cultural analysis, Rodríguez-Ortega describes n-dimensional vector spaces as techno-concepts for organizing and interpreting cultural material~\cite{rodriguez2022techno}. Vector representations provide a comparatively stable analytical interface across different models and architectures, although the structures they expose and their interpretation remain model-dependent.

Dimensionality reduction algorithms such as t-SNE~\cite{van2008visualizing} and UMAP~\cite{mcinnes2018umap} project high-dimensional vector spaces into two dimensions for visual exploration. Interactive visualization tools such as PixPlot~\cite{Duhaime2026pleonard212} and Collection Space Navigator~\cite{ohm2023collection} emphasize the visual exploration and cultural interpretation of media collections, while Embedding Projector~\cite{smilkov2016embedding} and Embedding Atlas~\cite{ren2025embedding} focus more broadly on the analysis of embedding structures and model representations. However, research involving embedding spaces goes beyond visualization and requires accessible, integrated workflows that connect collection data, computational representations, exploratory analysis, and the scholarly communication of findings.

EIDORA addresses this need through a project-based desktop application that integrates data management, embedding computation, interactive exploration, and publication-ready figure and animation production. Researchers can enter the workflow at different stages, working with existing representations or generating new ones, while managing and documenting their analytical process through a unified graphical interface. Following the example of network analysis software such as Gephi~\cite{bastian2009gephi}, EIDORA extends the concept of an integrated visual analysis environment to embedding spaces.

\section{The EIDORA Software}

EIDORA is developed in Python using the Qt framework for its cross-platform graphical interface. The interactive \emph{Canvas} uses a C++ rendering backend, combining GPU-rendered points with progressively loading media previews. Preview loading adapts to camera position, zoom level, and available resources to limit rendering and memory demands when navigating large collections.

Items are the central units of analysis in EIDORA. Each item has a stable identity linking its metadata and media assets, and can have multiple vector representations. This allows researchers to compare different models and representations of the same collection.

EIDORA organizes the research process into five interconnected workspaces, each providing tools for different aspects of the research workflow:

\noindent{\large\bfseries Media} workspace manages original media through the \emph{Media Sources} panel, making them available for embedding computation or linking to existing items. The \emph{Preview Assets} panel generates optimized previews for display and interactive inspection within projections, including image thumbnails, extracted video frames, short video or audio clips, and text previews. Media associations are many-to-many: multiple items can share an asset, while individual items can reference several assets.

\noindent{\large\bfseries Metadata} workspace manages the central Items table and links imported descriptive metadata tables to collection items. Researchers can associate source records with existing items, inspect and edit metadata, and define custom groups. Linked metadata fields become available for exploration, filtering, and visual encoding.

\begin{figure}[H]
\centering
\includegraphics[width=\linewidth]{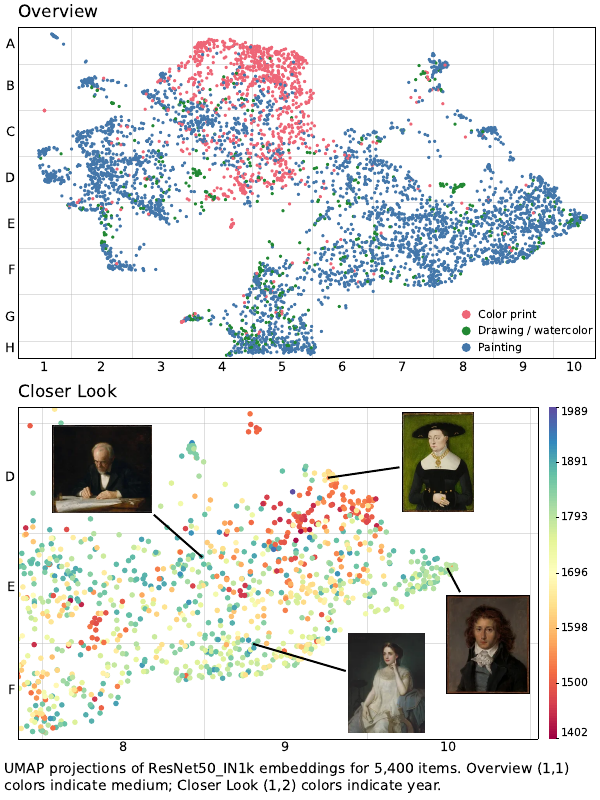}
\caption{Multi-panel figure with an alphanumeric reference grid, composed and exported from EIDORA. Views and item pins were prepared in the \textbf{Discovery} workspace, saved as snapshots, and arranged and adjusted in the \textbf{Figures} workspace.}
\label{fig:export}
\end{figure}

\noindent{\large\bfseries Embeddings} workspace supports the generation, import, and computational analysis of vector representations. The \emph{Models} panel provides access to the EIDORA Model Zoo, offering downloadable ONNX model packages hosted on \url{https://huggingface.co/EIDORA}, with standardized configurations for local execution on CPUs or supported GPUs. The \emph{Vector Data} panel manages computed and imported embeddings, supporting common formats such as CSV, JSON, NumPy, Parquet, Arrow, among others. Multiple vector sets can represent the same items, enabling comparisons across models and methods. Clustering algorithms can be applied to vector datasets, while a separate vector-reduction feature produces lower-dimensional representations for more efficient processing and storage, independently of the 2D projections used for visualization. Model configurations and computational parameters are recorded for documentation and reproducibility.

\noindent{\large\bfseries Discovery} workspace (as described in Fig.~\ref{fig:discovery}) brings together interactive projections, linked media, and metadata for exploratory visual analysis. Media previews can be displayed directly within projections, while interactive tooltips provide access to textual metadata, linked media, and on-hover audio and video playback. Researchers can investigate spatial patterns, neighborhoods, and clusters, examine their relationships to collection attributes, and compare alternative representations of the same items. Since dimensionality reduction can distort spatial relationships, nearest-neighbor search operates on the original vectors, allowing similarities to be examined independently of the 2D projection. Visual encodings, filtering, and slicing support both overviews of large collections and focused investigations across categories and ordered dimensions. Manual groupings support interpretive organization, while snapshots preserve analytical views for later comparison and figure production.

\noindent{\large\bfseries Figures} workspace enables researchers to create publication-ready single- and multi-panel figures (Fig.~\ref{fig:export}) from saved snapshots. Animations can be composed manually from multiple snapshots or generated automatically from ordered metadata sequences, for example using the \emph{Slicer} panel in the \textbf{Discovery} workspace. Figures and animations remain editable within the project, allowing subsequent revisions and exports.

Beyond visual outputs, EIDORA supports the export of vector datasets and projection coordinates for further analysis in external software. Method reports compile available model references, computational parameters, and visualization settings for export and reuse in methods sections and figure captions.

\section{Availability and Development}

EIDORA is freely available for Windows, macOS, and Linux at \url{https://eidora.org}. The project is open source, with its source code and ongoing development publicly accessible at \url{https://github.com/eidora-desktop/EIDORA}. Active development continues to expand the available embedding models, analytical methods, and software capabilities. Researchers and developers are encouraged to report issues, suggest features, and contribute to the project.

\section*{Acknowledgments}

EIDORA was developed at Images and Objects Lab (FAU Erlangen-N\"urnberg), led by Mila Oiva, whose encouragement and support made it possible. It builds on the author's doctoral research at Tallinn University and CUDAN (Horizon 2020 Grant No.\ 810961), supervised by Maximilian Schich. Special thanks to Neelesh Babu for helping with the Model Zoo and documentation, and to all workshop participants from DHSS, Stanford Libraries, and Big Data Linguistics (FAU), for their valuable feedback.

\par\vfill
\noindent\makebox[\linewidth][r]{\raisebox{6mm}[\height][0pt]{\includegraphics[width=26mm]{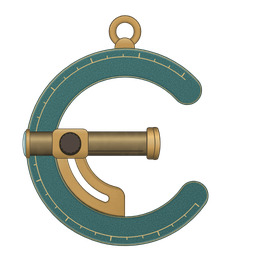}}}
\end{document}